\documentclass[fleqn]{article}
\usepackage{authblk}
\usepackage{graphicx} 
\usepackage{amsmath}
\usepackage{amssymb}
\usepackage{caption}
\usepackage{subcaption}
\usepackage{float}
\usepackage{amsthm}
\usepackage[margin=1in]{geometry}

\usepackage[T1]{fontenc}
\usepackage{microtype} 
\usepackage{setspace}
\usepackage{tikz}
\usepackage[style=numeric,sorting=none,backref=false, doi=false, url=false]{biblatex}
\usepackage{setspace}

\newtheorem{definition}{Definition}

\title{ The Dropout: Inequalities in the Preferential Attachment Model with Minority Exit Bias}

\begin{document}
\date{}
\author[1,2]{Kashish Jaswani}
\author[2]{Emma Schwentner}
\author[2]{Anh Duong Nguyen}
\author[2]{Barbara Keller}

\affil[1]{Indian Institute of Science Education and Research, Pune}
\affil[2]{Aalto University}
\maketitle

\begin{abstract}

\noindent Network models are a powerful framework for studying how minority marginalisation arises from micro-level dynamics. Studied mechanisms include entry barriers, unequal group sizes, homophily and preferential attachment, which can lead to a cumulative advantage for the majority group. Motivated by evidence that disadvantaged groups drop out of social settings such as academia or high-earning jobs more often, we focus on the less-studied phenomenon of \emph{biased attrition}. To do so, we extend the bipopulated minority-majority preferential attachment model to include group-based node removal. We analytically derive the power law exponents and use simulations to show that the degree distribution of the group with a disproportionately higher node removal loses its power law property, while the other group maintains it. We show that among the remaining nodes, biased removal widens the degree gap between the majority and minority groups while simultaneously decreasing within-group inequality for the group with disproportionately removed nodes. Biased attrition, even without group specific tie formation mechanisms, creates degree disparities between the groups. This cautions against attributing degree gaps in preferential attachment settings purely to tie formation mechanisms such as homophily, without taking attrition into account.
\end{abstract}

\newpage

\section{Introduction}

Social systems such as schools, workplaces or friendship circles consist of different social groups, defined, for example, by gender, ethnicity or background. These systems evolve continuously as members from different groups enter and exit regularly. Who enters and leaves, and at which rates, often differs by group. Students from disadvantaged socioeconomic backgrounds drop out of school more frequently \cite{school_dropout, dropout_highschool, dropout_vocational},  and turnover in workplaces differs by ethnicity \cite{WhyILeave, turnover_based_on_race}. In many scientific fields, women drop out of academic careers earlier and at higher rates, which has often been linked to motherhood, workplace climate, and a sense of belonging \cite{ceci_2014_WomenAcademicScience, kwiek_2025_QuantifyingAttritionScience, milojevic2018changing, cech_2019_ChangingCareerTrajectories}. When leaving these systems, members lose access to important resources the systems provide. Simultaneously, their resources, information or ties disappear with them, which in turn may adversely affect those who remain. Such social systems can be modelled as networks, in which members are represented as nodes and their relationships as edges between them. A node's degree then serves as a proxy for access to the network and its resources. Comparing degrees across groups can be used to study inequalities and the effect leaving can have on them.

Understanding how leaving impacts inequality builds on understanding how inequalities arise as networks grow. A widely used model for growing networks is the preferential attachment (PA) or Barabási-Albert model \cite{barabasi_emergence_1999}, in which new nodes connect following a \textit{rich get richer} rule. Already well-connected nodes accumulate edges with a higher likelihood, thereby producing a heavy-tailed degree distribution, characterised by the power law. While it is debated how many real-world networks follow a strict power law \cite{scalefreewelldone, broido_2019_ScalefreeNetworksAre}, these distributions are frequently observed \cite{Faloutsos1999, Redner_1998, Ebel_2002, Jeong_2000}. The PA model has therefore become a standard base for studying degree inequality in growing networks. It has been combined with several tie formation mechanisms to examine the joint impact on the degree distribution and global network structure.

To study the combined effects of these mechanisms on inequalities between groups, the PA model has been extended to a bipopulated setting in which nodes belong to either a minority or a majority group. Studied mechanisms include \textit{homophily}, which is the tendency to connect with nodes of the same group, and \textit{triadic closure}, the tendency to connect with friends of friends. It has been found that homophily exacerbates degree inequalities between groups \cite{avin_2015_HomophilyGlassCeiling, karimi_2018_HomophilyInfluencesRanking}. In contrast, triadic closure works against network segregation in homophilous networks and, overall, counteracts homophily in network formation \cite{abebe_2022_EffectTriadicClosure, bachmann_2026_NetworkInequalityPreferential}. These models assume that nodes remain within the system once they join and do not account for potential exit. 

Node removal has been studied in single-population network models \cite{declining_networks,budnick_2025_EffectPreferentialNode, ad_hoc_networks}, with particular emphasis on the behaviour of the degree distribution. In PA models, node removal leads to loss of the characteristic power law tail when the rate of leaving is high \cite{deng_2007_EffectNodeDeleting,budnick_2025_PhaseTransitionEvolving}. \textcite{chung_2006_ComplexGraphsNetworks} provide an analysis of a growth-removal model allowing for node and edge additions and random node and edge removal. They derive the degree exponent and show almost sure convergence to the power law. \textcite{moore_2006_ExactSolutionsModels} consider a model where nodes are added at each time step and a random node is removed with probability $\rho$. They show that the exponent increases as the network stops growing, or as $\rho \rightarrow 1$. Considering the PA model where at each time step a node is added with probability $p$ and removed otherwise, \textcite{deng_2007_EffectNodeDeleting} derive the power law exponent that is accurate as long as nodes are added often enough. Using simulations, they show that below a threshold for node addition probability, the distribution deviates from a power law towards an exponential. In these models, nodes are removed uniformly at random from one homogeneous group.

In a minority-majority setting, removal becomes more nuanced. In real-world scenarios, leaving is often systematic, with one group leaving more often than another. If leaving shapes the degree distribution, we expect groups with differing exit rates to behave differently. Such an unequal effect on the degrees of the two groups can be assessed through existing inequality measures. 

To the best of our knowledge, no prior work has modelled the effect of group-based node removal in a bipopulated network. We extend the minority-majority preferential attachment model to include node removal at group-specific rates and study the network of remaining nodes. We analytically derive the power law exponents by extending the mean-field approach of \textcite{deng_2007_EffectNodeDeleting} to two groups. Comparing the theoretical exponents with simulation fits shows that the group that is removed disproportionately loses the power law property, while the other group maintains it. Using the theoretical power inequality constant defined by \textcite{avin_2015_HomophilyGlassCeiling}, the model predicts a degree gap which increases with growing bias in leaving rates. This is consistent with the Mann-Whitney statistic computed on simulations, which shows that between-group inequality increases as removal bias grows. Degree gaps between groups can therefore arise from unequal exit alone, even without any group-specific tie formation mechanisms. This cautions against attributing degree gaps in empirical networks shaped by preferential attachment only to group-specific tie formation without accounting for leaving. 

\section{Model}

We consider the Barab\'asi-Albert network model where incoming nodes attach to existing nodes with probability proportional to their degree \cite{barabasi_emergence_1999}. We extend to the bipopulated setting and add node removal as an additional dynamic. Removal in the model can be varied to heavily affect one group, which allows us to study biased exits. Apart from preferential attachment, nothing guides how incoming nodes form connections, so a priori neither minority nor majority have an inbuilt group-based advantage in gaining degrees.

The initial network consists of $N_0$ isolated nodes. Each node is assigned a fixed group attribute: to the minority group with probability $f$ and to the majority group otherwise. At each time step $t$, with probability $p$, a new node is added. It is assigned to the minority group with probability $f$, and to the majority otherwise. The new node connects to $m$ existing nodes through preferential attachment. The edges are undirected, and multiedges are not allowed. It connects to node $i$ with probability 
\begin{align}
    \mathbb{P}(i) = \frac{d_t(i)+1}{\sum_{j \in V_t}(d_t(j)+1)}
\end{align}
where $d_t(i)$ is the degree of node $i$ and $V_t$ is the set of nodes in the network at timestep $t$. The above definition makes it possible for isolated nodes to gain edges. Note that attachment does not depend on the group attribute; both groups follow the same \textit{rich-get-richer} mechanism. 

With probability $1-p$ a node is deleted, together with its edges. This node is chosen uniformly at random from the minority group with probability $r$ and otherwise chosen uniformly at random from the majority group. The parameter $r\in (0,1)$ controls the bias in removal. We exclude the cases $r=0$ and $r=1$ where nodes are removed from only one of the two groups. Note that when $r=f$, the entry and exit rates of both groups are equal; as the network grows, each group's population share within the system stays at the entry share and thus removal is unbiased. The parameter $f\in (0,0.5]$ controls the minority group size, setting $f =r=0.5$ creates two groups of equal size. 
We require $p > 0.5$ to ensure the network is growing on average, ensuring more nodes enter than leave. In the remainder of the paper, we refer to $p$ as the node addition probability, $f$ as the minority entry share and $r$ as the minority exit share.

On average, the increase in the number of nodes at each time step is $p - (1-p)=2p-1$, hence the expected total number of nodes at any given time $t$ is given by $\displaystyle N(t) = (2p-1)\cdot t $. Similarly, the expected number of minority nodes at any given time $t$ is $\displaystyle N_{min}(t) = (p \cdot f - (1-p) \cdot r)\cdot t$ and the expected number of majority nodes is $ \displaystyle N_{maj}(t) = (p \cdot (1-f) - (1-p) \cdot (1-r)) \cdot t$.

We want to ensure both the minority and majority groups are growing, which is the case if and only if the expected number of both minority and majority nodes are positive; $N_{min}(t) >0$ and $N_{maj}(t) > 0$. This lets us derive additional bounds for $r$, we assume these bounds in all our derivations and simulations.
\begin{align}
       \max(0, 1 - \frac{p \cdot (1-f)}{1-p}) < r < \min(1,\frac{p \cdot f}{1-p}).
\end{align}

\begin{figure}[H]
	\centering
    	\includegraphics[width=0.45\linewidth]{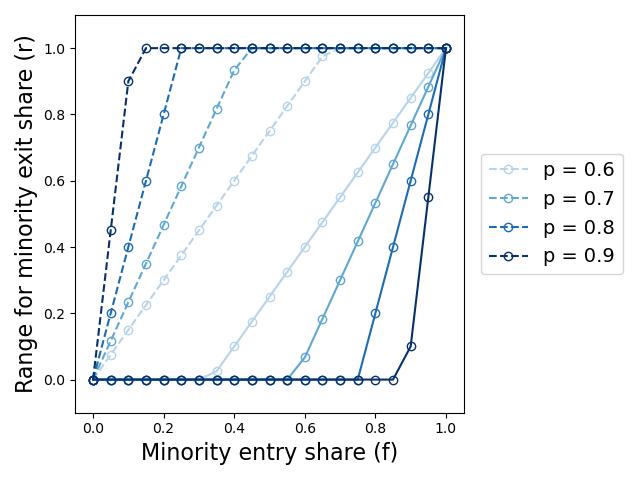}
	\caption{\textbf{Limits of $r$ for which both sub-networks are growing.} As node addition probability $p$ increases, the range for which we can analyse the model widens.
    This is because at high $p$, very few nodes get deleted, so extreme values of $r$ will not affect the subpopulations and both will continue to grow. This provides a basis for our simulations, where given $p$ and $f$, we have the $r$ values for which we can simulate the network without running out of nodes in either group.}
    \label{fig:r_limits}
\end{figure}
Without removal, the degree distribution follows a power law $P(k) \propto k^{-\gamma}$  with degree exponent $\gamma = 3 + 1/m$ \cite{PhysRevLett.85.4633}. In our case, attachment does not depend on group membership; therefore this holds for both groups when $p=1$ (see Methods). Previous work on node removal in preferential attachment models has shown that as $p$ decreases, the degree distribution deviates from a pure power law distribution \cite{deng_2007_EffectNodeDeleting, moore_2006_ExactSolutionsModels}.

Removal of nodes shortens the time a node spends in the network. If this removal is biased, such that the minority group leaves disproportionately ($r>f$), then minority nodes grow in degree less frequently since they, on average, stay in the system for a shorter period compared to majority nodes. While both groups share the exact same tie formation rule, such time disadvantage translates into degree accumulation gap as minority cumulates fewer ties total and falls further behind as new nodes favour high-degree nodes. We expect this effect to reinforce itself over time. In the following section, we formalise the effect this has on the degree distributions of both groups and node degree inequalities.

\section{Results} 
\subsection{Loss of power law under node removal}

In order to study the effect of the additional node removal dynamic on the preferential attachment model, we first derive the degree exponent for the majority and minority groups. Using a mean-field approximation,
\begin{align} \gamma_{maj} = \frac{1}{A} \cdot \frac{(1-p) \cdot (1-r)}{N_{maj}} + \frac{(A+1)}{A} \end{align} 
 \begin{align}
	\gamma_{min} = \frac{1}{A} \cdot \frac{(1-p)\cdot r}{N_{min}} + \frac{(A+1)}{A}
\end{align}

where $A$ is a constant depending on $p,f,r,m$. $\gamma_{maj}$ and $\gamma_{min}$ are the degree exponents of the majority and minority groups respectively. Here $N_{maj} = p\cdot (1-f) - (1-p) \cdot (1-r)$ and $N_{min} = p \cdot f - (1-p)\cdot r $. For the case when $p = 1, \gamma_{maj} = \gamma_{min} = 3 + 1/m$ (see Methods).

\begin{figure}[H]
	\centering
    \includegraphics[width=1\linewidth]{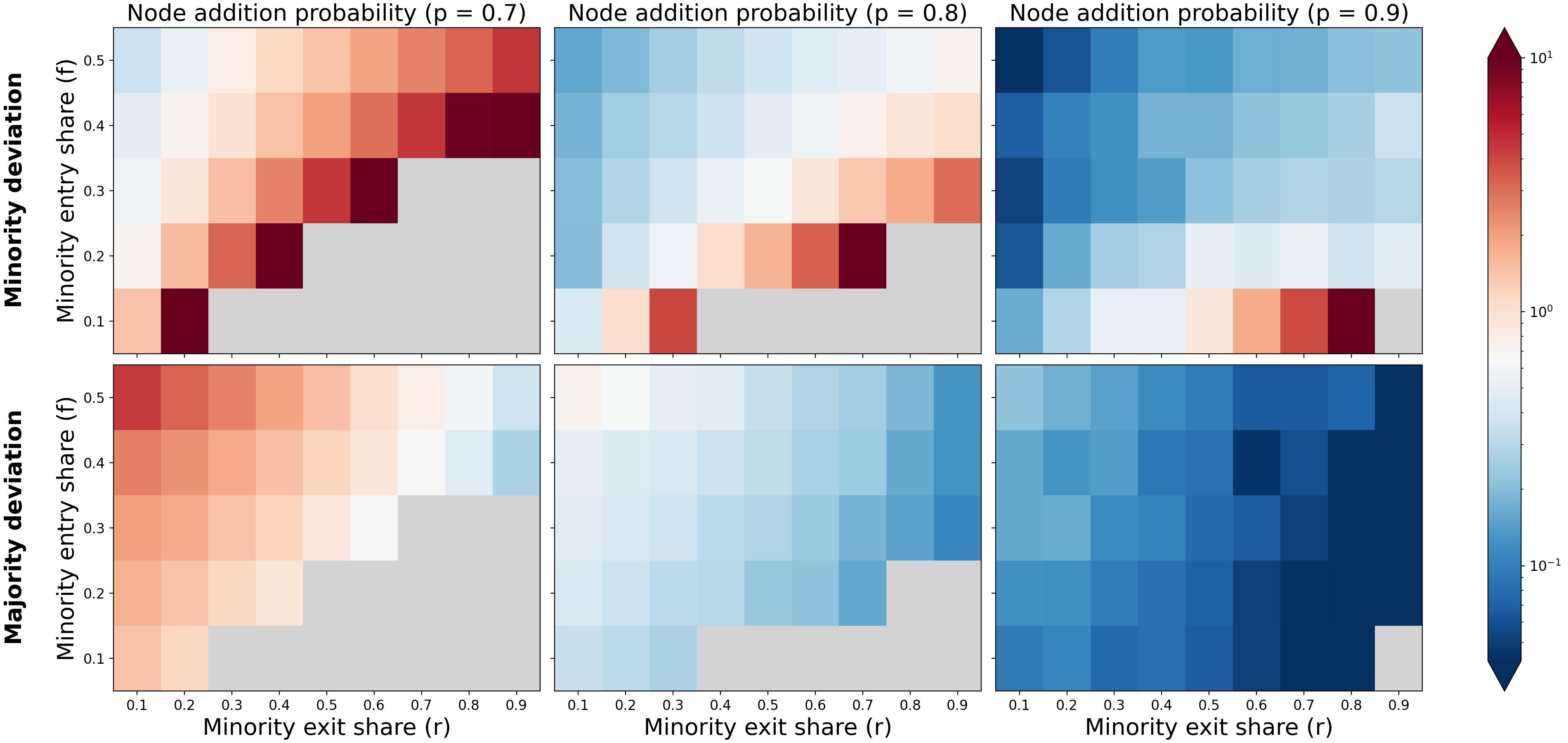}
	\caption{\textbf{Absolute deviation of theoretical exponent from simulation fit for minority and majority.} We vary minority entry share $f$ from 0.1 to 0.5 in order to show effect on both the minority and majority. This pattern of deviation holds for higher values of $f$ as well. The simulation values are the power law fits of the complementary cumulative distribution function $\mathbb{P}(K >k)$. This is based on $40$ simulations with $10^5$ nodes each. The cells which are masked fall outside the range of feasible $r$ values.}
    \label{fig:deviation_plot}
\end{figure}

Figure~\ref{fig:deviation_plot} is a heatmap showing the deviation between theoretical exponents and those obtained through simulations, where we fit the power law on the complementary cumulative degree distributions (ccdf). To better understand the combined effects of $r$ and $f$ we fix $p \in \{0.7,0.8,0.9\}$ and $m = 5$ in our simulations. 

The calculated degree exponent matches the power law fit closely for higher values of $p$. For $p = 0.7$ we already see that our mean field analysis does not hold well. When we fix $p$ and vary $r,f$ the two groups show opposite behaviour. For any $f \in (0,0.5]$ and $r \gg f$, the minority degree exponent calculated from the simulations deviates from the theory, the extent of which depends on $p$. At the same time, the majority exponent moves towards the fit. This is explained by observing that node removal is governed solely by minority removal share $r$, there is no other bias. The preferential attachment mechanism and the resulting power law implies a degree distribution dominated by low degree nodes and a few hubs. Removing nodes at a high rate and uniformly at random will remove hubs and low degree nodes with equal probability. Low degree nodes are added back to the system by design, but there is not enough time for nodes to grow and hubs to form. Thus, when the minority group is facing high removal, it is dominated by low degree nodes and almost no hub nodes which implies loss of power law behaviour. In the same regime of high $r$, majority nodes stay in the system for longer and accumulate degree, we thus expect the opposite behaviour. We can use a similar argument for the case $r<f $, where minority nodes survive longer in the network, while majority nodes leave with higher probability. As $r \ll f$, the minority degree exponent gets closer to the analytical derivation while the majority deviation increases. To make this deviation explicit, in Methods (Figure \ref{fig:ccdf_plot}), we plot the ccdf fits compared to the theoretical slope and show this deviation explicitly for certain parameters.

\begin{figure}[H]
	\centering
    	\includegraphics[width=0.8\linewidth]{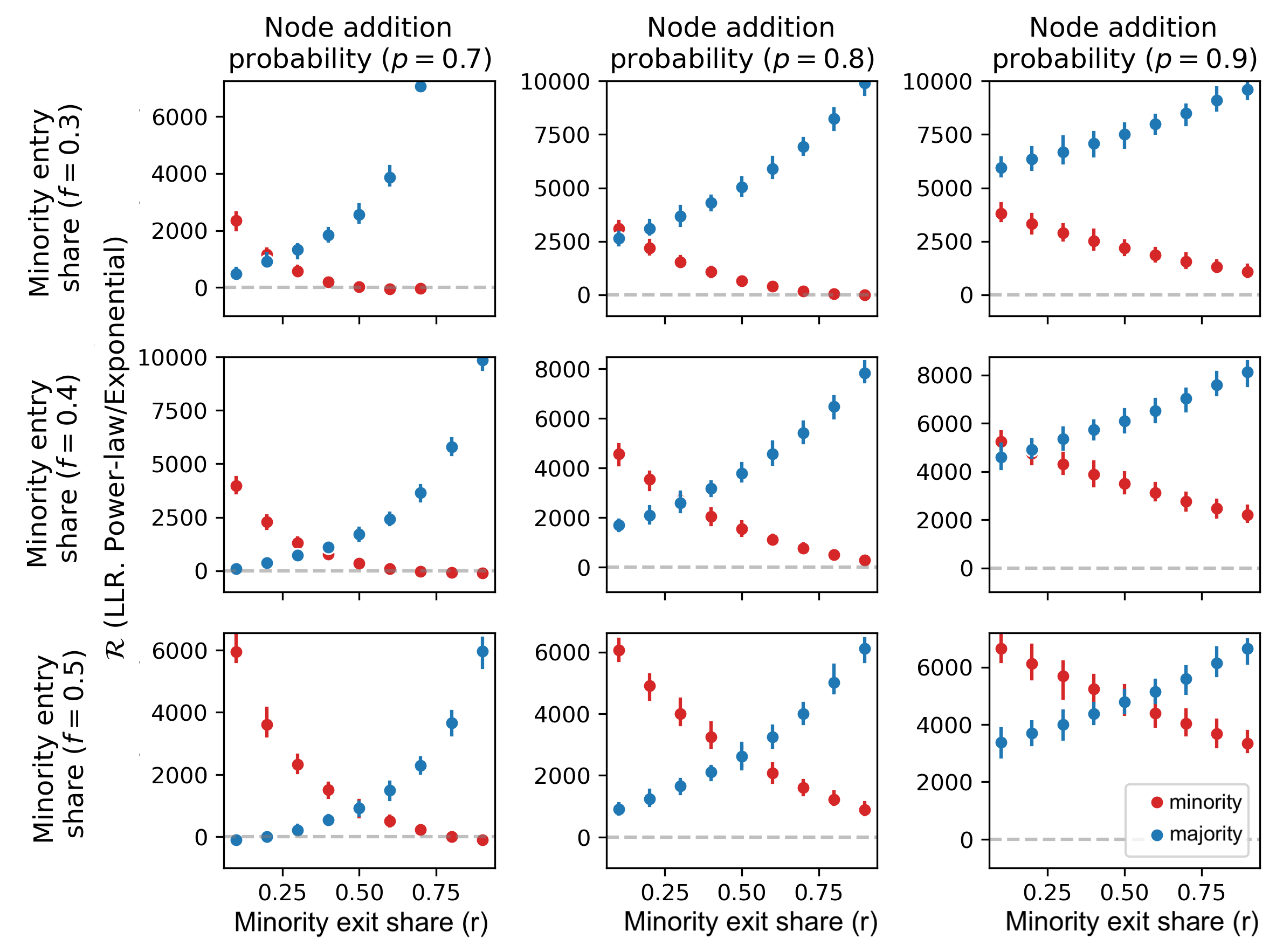}
	\caption{\textbf{Log-likelihood ratios $\mathcal{R}$ (95\% CI) of power law and exponential distribution fits on simulated minority and majority degree distributions.} $\mathcal{R}>0$ indicates power law fits simulated degree distribution more than exponential while $\mathcal{R}<0$ indicates exponential is the better fit.}
    \label{fig:deviation_ratio}
\end{figure}

\textcite{deng_2007_EffectNodeDeleting} qualitatively observe the degree distribution shifting from power law to exponential form when $p \rightarrow 0.5$ (regime where the network grows very slowly). Using numerical simulations, we further investigate this effect on majority and minority groups with varying removal bias $r$. Specifically, our procedure follows the log-likelihood test proposed by \textcite{clauset2009powerlaw}, which provides a direct comparison of the likelihoods of simulated degrees under fitted power law and exponential distributions. We obtain log-likelihood ratio $\mathcal{R}=\sum^n_{i=1}[\ln p_1(x_i)-\ln p_2(x_i)]$ where $p_1(x)$ and $p_2(x)$ denote fitted power law and exponential distributions to simulated degrees using the maximum-likelihood method. Figure \ref{fig:deviation_ratio} shows $\mathcal{R}$ for minority degrees and majority degrees across different parameter settings in our simulation. As removal bias against minority grows ($r \gg f$), their degrees gradually shift from clear preference for power law fits $\mathcal{R}>0$ to no preference $\mathcal{R}\approx0$ across various settings, and to $\mathcal{R}<0$ in low node addition probability regime ($p=0.7$). On the contrary, majority degrees show clear preference to power law, including $p=0.7$ settings. We thus expect that for $p > 0.5$ there is loss of  power law when removal rate of a group exceeds its entry rate. 

\subsection{Measures of Degree inequality}
  
In this section, we show that biased removal leads to inequality in node degrees between the two groups but reduces the inequality within the disadvantaged group. We use analytically derived average degree formulas for both groups and calculate the power inequality constant $c$. Using simulations, we show the impact on between-group inequality with the Mann-Whitney statistic and use the Gini coefficient as a measure for within-group inequality. 

\subsubsection{Power inequality}

As removal becomes more biased, the average degree of the minority group falls relative to that of the majority. We quantify this using the following definition by \textcite{avin_2015_HomophilyGlassCeiling}, which compares the average degrees of two groups.

\begin{definition}
    (Power Inequality) A graph sequence $G(t)$ exhibits a power inequality effect for the minority nodes if the average power of a minority node is lower than that of a majority node, i.e., there exists a constant $c < 1$ such
that \begin{center}
    $\displaystyle \lim_{t\to\infty} \frac{\frac{1}{N_{min}(t)} \sum_{v \in min}d(v)}{{\frac{1}{N_{maj}(t)} \sum_{v \in maj}d(v)}} = c$. 
\end{center}
\end{definition}  

\begin{figure}[H]
	\centering
    	\includegraphics[width=1\linewidth]{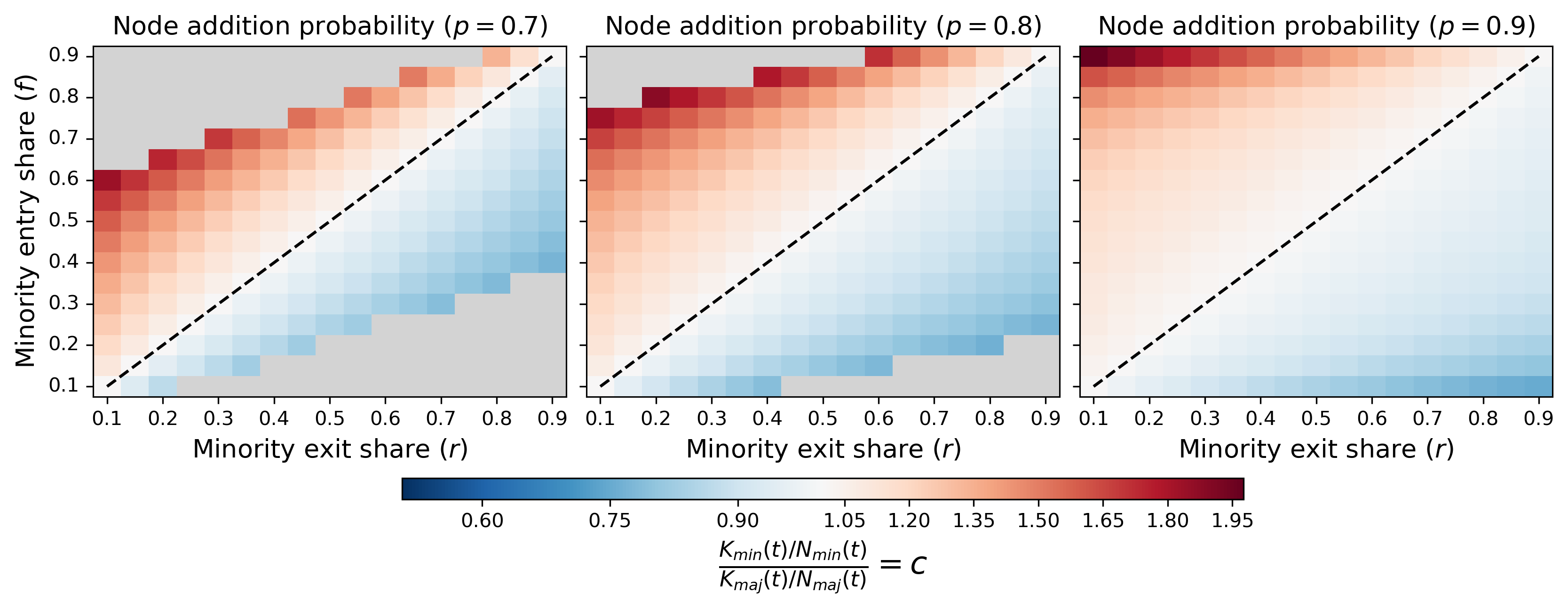}
	\caption{\textbf{Power inequality constant $c$ across varying $f$ and $r$ settings.} Let $K_{maj}(t)$ and $K_{min}(t)$ denote the total majority and minority degree at time $t$. $N_{maj}(t)$ and $N_{min}(t)$ are as defined above. The heatmap shows the theoretical power inequality constant $c$ for varying minority entry share $f$ and minority exit share $r$, $p \in \{0.7,0.8,0.9\}$; $c<1$ (in blue) indicates that the minority is in a worse position compared to the majority, for $c>1$ (red) the majority is in a worse position and $c=1$ indicates equal average degree. Note that for all values of $p$ the heatmap is separated by the dashed line which marks $f=r$ for which we observe no power inequality, i.e. $c=1$. The cells which are masked fall outside the range of feasible $r$ values.}
    \label{fig:theoretical_power_ineq}
\end{figure}

Figure \ref{fig:theoretical_power_ineq} gives the power inequality constant for our model with node removals, calculated from the average degrees formula derived for both groups (see Methods). The heatmap in all three cases shows opposite behaviour about the line $r=f$, where the entry share of the minority is equal to its exit share. On this line we observe no power inequality, i.e., $c=1$. In this setting, there is equal advantage for degree growth, thereby creating a setting with no group-based inequality. In the regime $r > f$, the minority share of removal is higher than its entry share and thus minority nodes are facing a higher risk of removal. Minority nodes remain in the system for a shorter time, allowing for less accumulation of edges through preferential attachment. Thereby, a power inequality starts to emerge, with the power inequality constant $c$ falling below $1$. When $r<f$, the opposite happens, with $c>1$ indicating a reverse power inequality as the majority faces a higher removal risk. For all fixed choices of $p > 0.5$, as the distance between the entry share and exit share of a group increases, the power inequality becomes stronger. The strength of this effect depends on $p$.  

\begin{figure}[H]
	\centering\includegraphics[width=0.8\linewidth]{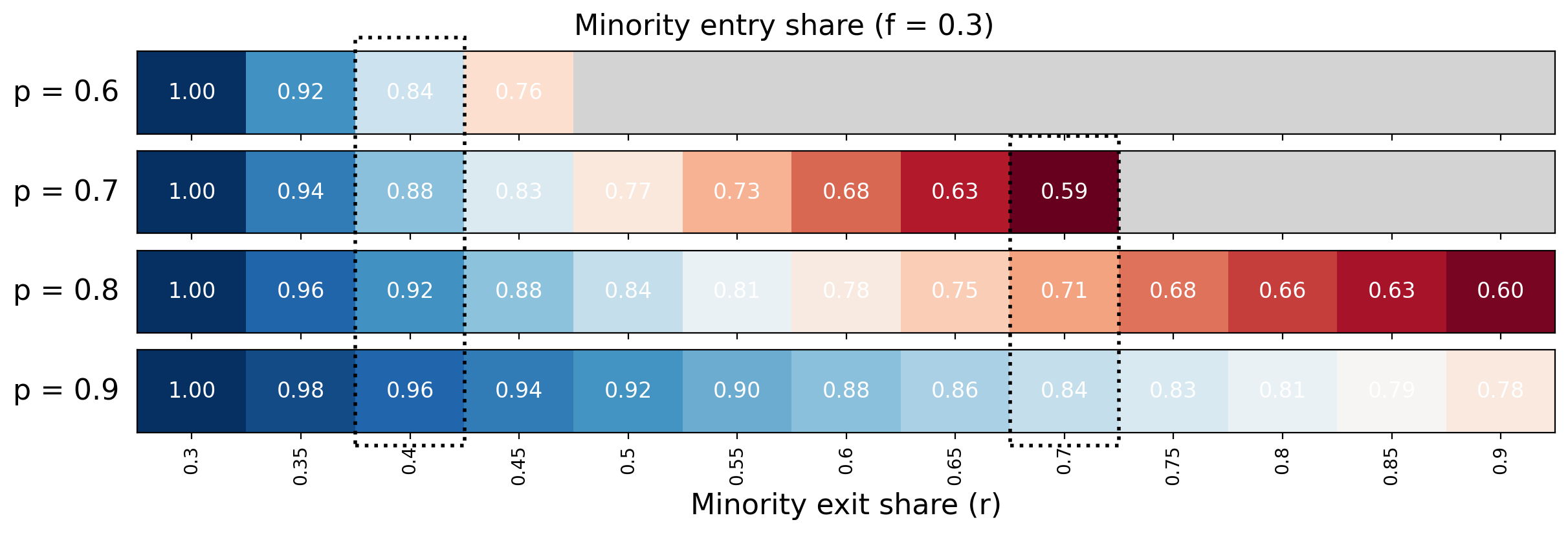}
	\centering
    	\includegraphics[width=0.8\linewidth]{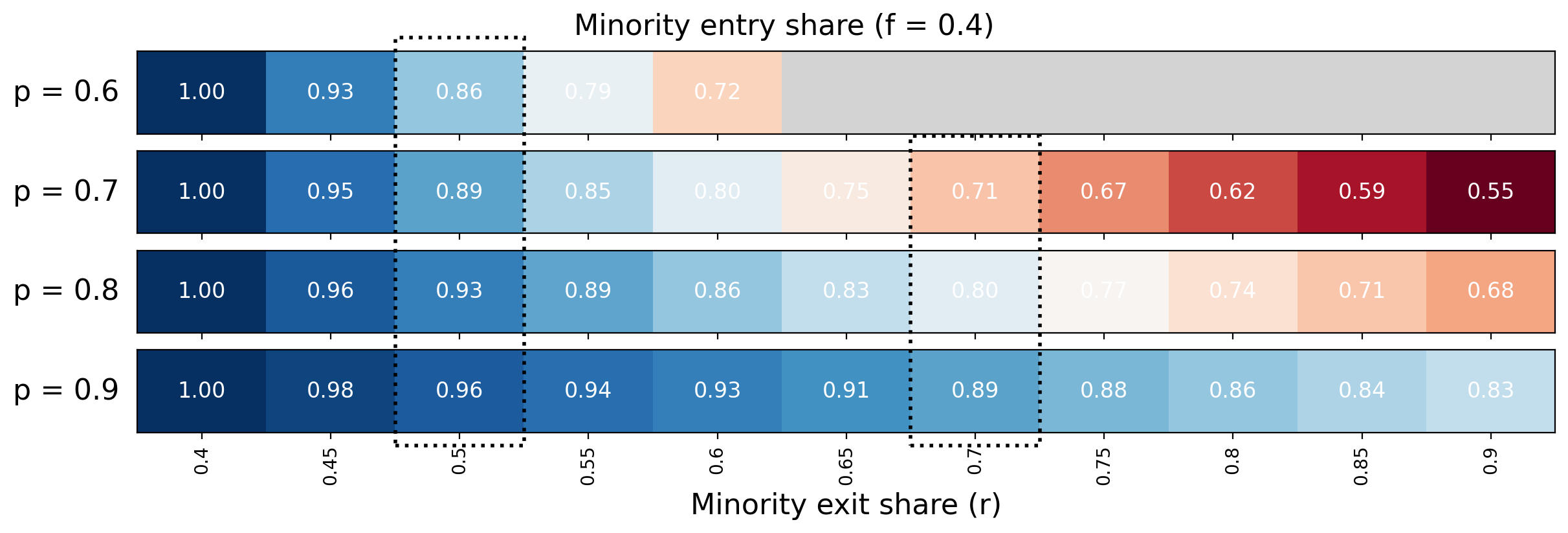}
	\caption{\textbf{Power inequality is an increasing function of $p$ when $f$ and $r$ are fixed.} The figure shows the power inequality constant $c$ for a fixed minority entry share $f$, plotted against the minority exit share $r$, for values $r>f$. Each row corresponds to the probability $p \in \{0.6, 0.7, 0.8, 0.9\}$. For $c=1$ the two groups have equal average degree. For $c<1$ the minority is in a worse position compared to the majority, with lower values indicating higher inequalities. The dotted box shows that as $p$ increases, the constant $c$ increases which indicates an improvement in the position of the minority group in the network.}
    \label{fig:power_ineq_f_fixed}
\end{figure}

Figure \ref{fig:power_ineq_f_fixed} shows the power inequality constant $c$ plotted against $r$ for fixed minority entry share $f$ at $0.3$ and $0.4$. For $r>f$ the minority are at a disadvantage in the system, and all $c$ values are below 1. At a fixed $r$, the power inequality constant $c$ increases as the node addition probability $p$ increases. The gap in average degree between the two groups narrows with higher $p$. This is because fewer nodes are removed from the system overall and the average times for edge accumulation for the two groups are more similar. 

\begin{figure}[H]
	\centering
    	\includegraphics[width=0.9\linewidth]{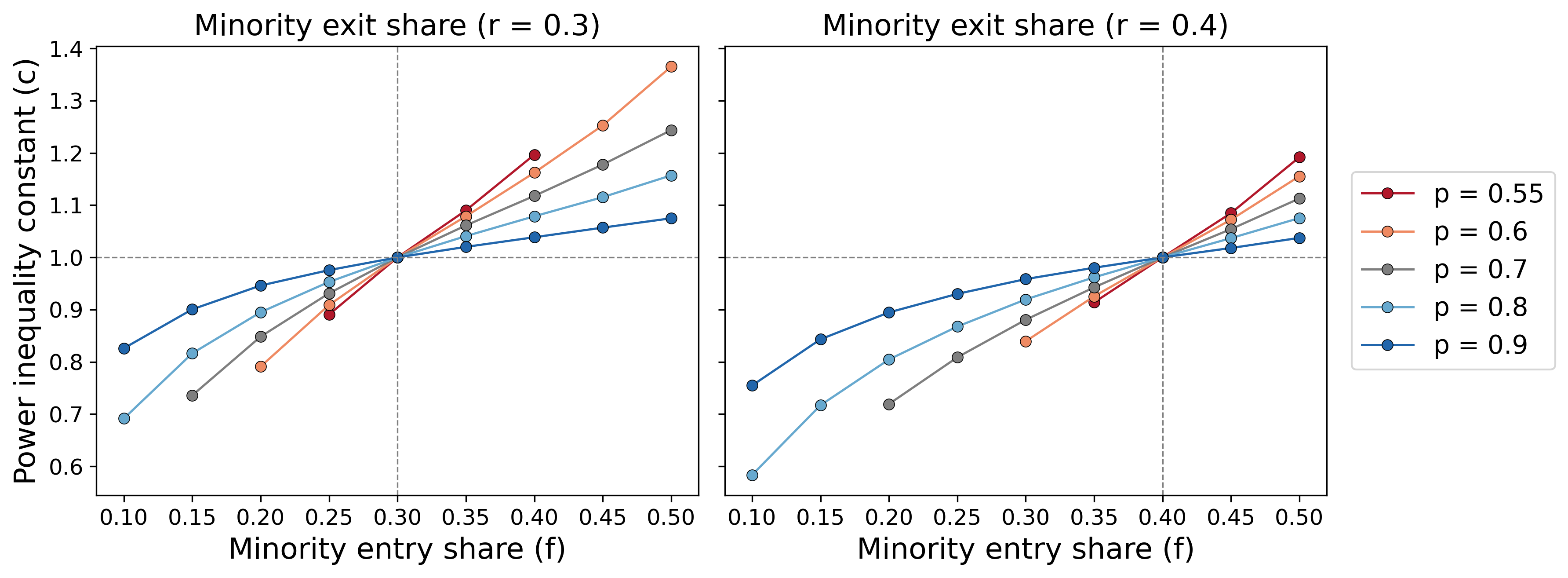}
	\caption{\textbf{Steeper increase of power inequality constant $c$ for lower values of $p$ and $f$ is varying.} The figure shows the power inequality constant $c$ for a fixed minority exit share $r=0.3, 0.4$, plotted against the minority entry share $f$; each function shows a separate node addition probability $p \in \{0.6, 0.7, 0.8, 0.9\}$. The $c$ value is interpreted as in Figure \ref{fig:power_ineq_f_fixed}.}
    \label{fig:power_ineq_r_fixed}
\end{figure}

Figure \ref{fig:power_ineq_r_fixed}  shows the power inequality constant $c$ plotted against $f$, for fixed minority exit share $r$ at $0.3$ and $0.4$. At lower $p$ values, increasing the minority entry share $f$ has a higher impact on the inequality constant $c$ than at higher $p$ values. Hence, $c$ is more sensitive for low $p$ values, where even a slight change in entry share $f$ can greatly improve the position of the minority relative to the majority. This can be observed by the steeper increase in $c$ for $p = 0.6$ as compared to $p=0.9$. For $p \in (0.5,0.6]$, where the range of $r$ is limited (see Figure \ref{fig:r_limits}), this increase is even steeper. 

\subsubsection{Mann-Whitney statistic}
Disproportionately removing minority nodes creates a setting where the minority group as a whole has lower degree visibility. Repeatedly removing nodes that have accumulated high degree leaves a network which mostly consists of low degree nodes. We quantify this form of inequality using the Mann-Whitney statistic \cite{mann1947test}, a second measure of between-group degree inequality. It measures the probability that a randomly selected node from the minority group has higher degree than a randomly selected node from the majority group.  A probability value above $0.5$ indicates that the minority are at an advantage, and a value below $0.5$ an advantage to the majority.

\begin{figure}[H]
	\centering
    	\includegraphics[width=1\linewidth]{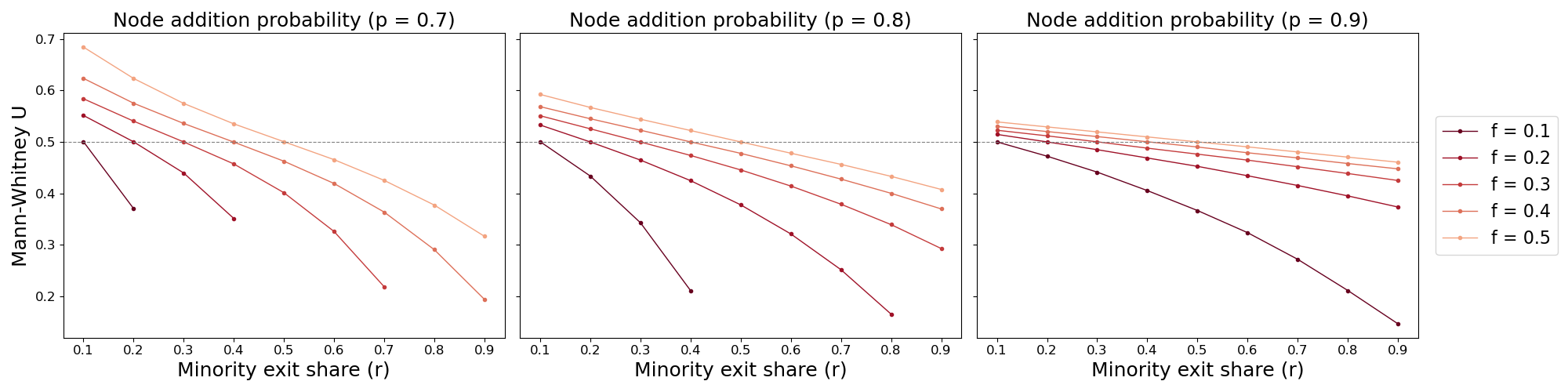}
	\caption{\textbf{Decrease of the Mann-Whitney statistic with increasing minority exit share $r$.} Each curve represents a different minority entry share $f \in \{ 0.1, 0.2, 0.3, 0.4, 0.5\}$; each subplot shows a different node addition probability $p \in \{0.7,0.8,0.9\}$. Results are averaged over $40$ simulations with network size $10^5$ and $m=5$.}
    \label{fig:MannWhitney}
\end{figure}

Figure \ref{fig:MannWhitney} shows that when $r=f$, the statistic takes the value $0.5$, which indicates equality between the two groups, as neither tends to have higher degree than the other. For all combinations of minority exit share $r$ and entry share $f$ where there is a removal bias $r>f$, the statistic takes values below $0.5$. The degree of a randomly chosen minority node is less likely to be higher than that of a randomly chosen majority node, which indicates a disadvantaged position of the minority. For example, for node addition probability of $0.7$, if $30\%$ of nodes entering but $50\%$ of the nodes exiting the system are from the minority, then in only $40\%$ of minority-majority pairs is the minority of a higher degree. When the removal is biased in the other direction $r<f$ and the majority is removed at a higher proportion compared to its entry proportion, the Mann-Whitney statistic shows the opposite;  the degree of a randomly chosen majority node is less likely to be higher than that of a randomly chosen minority node. 

As $p$ increases, the statistic takes values which diverge less from $0.5$. Nodes are rarely deleted, which leads to less impact on the degree wealth of the two groups. For $f \geq 0.3$, despite high values of $r$, the statistic is close to $0.5$. However, for $f < 0.3$, and $r$ very high, the minority is still at a massive disadvantage. Thus, a higher $p$ value cannot offset the effect of a very low minority entry share. This explains the very low value of the Mann-Whitney statistic for $p = 0.9$ and $f = 0.1$.

\subsubsection{Gini coefficient}
We now use the Gini coefficient to examine the effect of removal bias on both the majority and minority groups separately. This measure of \textit{within-group degree inequality} in social networks is primarily driven by the preferential attachment mechanism \cite{barabasi_emergence_1999} which by construction leads to inequality in degree accumulation. To understand the effect of biased removal, we look at the coefficient for both groups separately. A value of $0$ indicates perfect equality and $1$, extreme inequality.

\begin{definition}(Gini coefficient for majority group) Gini$_{maj}(t)$ is given by \begin{center}
$\displaystyle \frac{\sum_{i \in maj} \sum_{j \in maj} |k(i) - k(j)|}{2N_{maj}(t) \sum_{i\in maj} k(i)}$
\end{center} 
where $k(i)$ is the degree of node $i$ at time $t$ and $N_{maj}(t)$ is the total number of majority nodes at time $t$. 
\end{definition} 
Gini$_{min}(t)$ is defined analogously.
\begin{figure}[H]
	\centering
    	\includegraphics[width=1\linewidth]{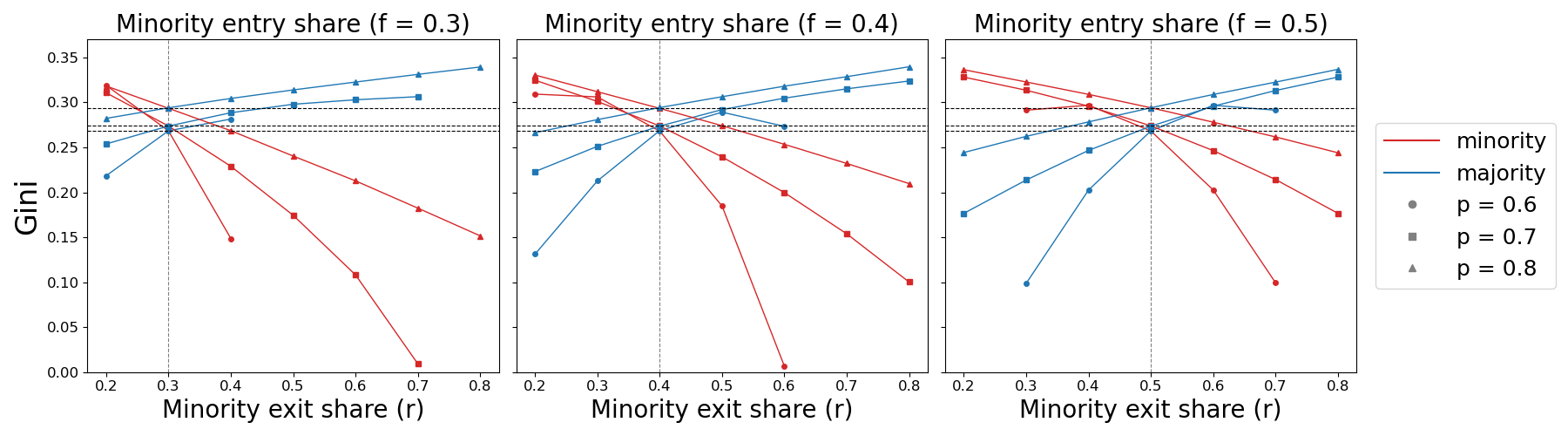}
	\caption{\textbf{Decrease in Gini$_{min}$ and simultaneous increase in Gini$_{maj}$ as minority exit share $r$ increases.} The figure shows values taken by Gini$_{maj}$ and Gini$_{min}$ for $p \in \{0.6,0.7,0.8\}$. We fix minority entry share $f \in \{0.3,0.4,0.5\}$ and plot against minority exit share $r$. The vertical line shows that when $r=f$, Gini$_{maj} =$ Gini$_{min}$. The only bias that exists is from preferential attachment, which in this case affects both groups similarly. When $r=f$, and for a fixed $p$ the coefficient takes the same value across $f$. This indicates that when $r=f$, the coefficient only depends on $p$, as shown by the horizontal dotted line. The case $f=0.5$ reduces to the  preferential attachment model where we do not need to distinguish groups, thus giving us a symmetric plot about $r = 0.5$.  Results are averaged over $40$ simulations with network size $10^5$ and $m=5$.}
    \label{fig:Gini}
\end{figure}

Each of the plots in Figure \ref{fig:Gini} can be understood by looking at three regimes. $(1)$ $r > f:$ Here, the minority nodes do not remain in the system long enough to accumulate degree. The \textit{rich get richer} mechanism is hindered because nodes do not get enough time to gain degree, and those that already have a high degree may be removed. The result is a group where most nodes have low degree leading to low within-group inequality. $(2)$ $ r<f:$ An argument similar to that in $(1)$ explains the lower Gini coefficient of the majority group. In this case, the minority group as a whole is at an advantage. Most of its nodes survive; preferential attachment and a lower removal rate together contribute to a higher Gini coefficient. $(3)$ $r = f:$ In this regime there is no group-based inequality in degree accumulation thereby leading to the same Gini coefficient for both groups. Overall, we observe a negative correlation between the Gini coefficients of the two groups, with the more advantaged group also having higher within-group inequality. 

As observed in Section $3.1$, when the difference between the entry and removal rates of a group increases, the group's degree distribution loses its power law structure. This also explains the behaviour of Gini$_{maj}$ and Gini$_{min}$. A degree distribution which follows a power law (in our model this results from preferential attachment mechanism) gives a higher Gini coefficient. This is due to the structure of power law where there are a large number of low degree nodes and a small fraction of nodes having very high degree. As $r$ increases and the minority faces high removal, hubs are removed frequently. Nodes are not allowed to grow and the resulting minority network consists primarily of low degree nodes. The degree distribution of this group loses the power law structure and we observe a simultaneous decline in Gini$_{min}$. 

\section{Discussion}

In this paper we extend the bipopulated Barab\'asi-Albert preferential attachment model (with initial attractiveness) to include node removals \cite{PhysRevLett.85.4633}. \textcite{deng_2007_EffectNodeDeleting} consider the analogous single group setting. Their analysis reveals that with slight node removal ($0.9 \leq p < 1$) the degree distribution still exhibits a power law, which then crosses over to an exponential regime when $0.6 < p < 0.9$. Here $p$ is the node addition probability, as in our model. In the setting where we have a minority-majority split in the network, it is interesting to study the effect of biased removal on the two groups separately. Under the assumption that the degree distribution of both groups follows a power law, we follow the mean field analysis of \cite{deng_2007_EffectNodeDeleting} to obtain the exponents from a generalised power law form. However, as we reduce $p$, the calculated exponent increasingly deviates from the simulation fits. 

Focusing on the effect of removal bias on both groups, we observe contrasting behaviour of the degree distributions. For any minority entry share $f \in (0,0.5]$, as we increase the minority exit share $r$ and remove minority nodes more frequently, we move towards a degree distribution which loses the power law behaviour. At the same time, the majority degree distribution exhibits strong power law behaviour, as these nodes are rarely removed. This is consistent with the results obtained in the single group case if we view each group's subnetwork separately. Increasing $r$ places the minority group in the transition regime and simultaneously the majority group in the power law regime. 

Our bipopulated setting allows us to study the effect of biased removal on inequalities amongst the nodes which remain in the network. As discussed earlier, we draw inspiration from academic collaboration networks and we will now discuss our results in this context. An analysis of the power inequality, which is the ratio of the average degrees of the minority and majority, reveals that when minority exit share $r$ is higher than the entry share $f$, the power inequality constant $c < 1$. This suggests the following: when women leave academia at a higher rate than they enter, the women who remain are adversely affected, and as a group, their degree visibility decreases. Previous work indicates that academic networks are homophilous, with male scholars exhibiting a stronger homophilic tendency in collaboration and mentorship networks, particularly for STEM fields \cite{Nguyen2025MindTheGap, KWIEK2021101171, wang2023gender}. We speculate that node removal may further weaken the position of the remaining minority nodes in the network. The in-group support decreases, and, due to homophily, fewer connections are formed with majority nodes. 

Having values of the constant $c$ and knowing how it changes with respect to parameters $r,f,p$ gives us insight into ways to improve the position of the minority nodes in the network. For example, in Figure \ref{fig:power_ineq_f_fixed}, when we fix $r$ and $f$ and increase $p$, $c$ increases. This indicates that we are moving towards a setting where both groups have an equal advantage for degree accumulation. In reference to academic networks, our model suggests that reducing the number of dropouts, irrespective of gender, improves the position of women. Figure \ref{fig:power_ineq_r_fixed} highlights that for lower values of $p$, even a slight increase in $f$ leads to a large increase in $c$. Given high attrition rates in academic networks \cite{ceci_2014_WomenAcademicScience, kwiek_2025_QuantifyingAttritionScience, milojevic2018changing, cech_2019_ChangingCareerTrajectories}, we believe that the value of $p$ estimated from these networks is relatively low. Our model suggests that, in current academic networks, even a small increase in the share of women entering can substantially benefit the group of women existing in the network. Which parameters to change depends heavily on the context, but our calculations provide some guidance in deciding how and by how much inequalities decrease. This work cautions against considering only tie formation mechanisms as drivers of between-group inequality. Inference from a single snapshot of the network may lead to the incorrect conclusion that inequalities emerge solely through tie formation, and it is possible that biased removal has exacerbated these. 

It is important to state the limitations of our model which may guide future work. First, we have not considered a standard network mechanism, homophily, the tendency to connect with nodes that share the same attribute. Homophily could worsen existing inequalities because minority nodes exit at a higher rate and majority nodes prefer to connect among themselves. We excluded it primarily to focus on the combined effects of $r$ and $f$ on the resulting degree distribution. Future work could incorporate such a parameter and follow a different approach for deriving the power law exponents, as in \cite{moore_2006_ExactSolutionsModels, cooper_2004_RandomDeletionScaleFree} and study the interplay of preferential attachment, node removal and homophily. 

Second, nodes within each group are removed uniformly at random, which may not be the case for many real world settings. In the context of academia, for example, nodes that have consistently low degree (indicating fewer collaborators) would likely leave more often, and this type of removal may cause less harm to the remaining nodes. Such alternative mechanisms may also lead to different behaviour of the degree distribution. Finally, it is important to validate our results on empirical networks and simulate the suggested parameter changes to decide whether there is any improvement for the minority group in the network. However, it is generally hard to collect data on nodes which have left the network, and we may have to estimate exit from missing ties or existing neighbours' collaborations. 

\section{Methods} 
We provide the analytical derivation for formula of power inequality and the degree exponent. 
\subsection{Power Inequality}
Let $K_{min}(t)$ and $K_{maj}(t)$ denote the total minority and total majority degree at time $t$.
\cite{avin_2015_HomophilyGlassCeiling} provides the following definition for power inequality, 

     A graph sequence $G(t)$ exhibits a power inequality effect for the minority nodes if the average power of a minority node is lower than that of a majority node, i.e., there exists a constant $c < 1$ such
that \begin{center}
    $ \lim_{t\to\infty} \displaystyle \frac{K_{min}(t)/{N_{min}(t)}}{{K_{maj}(t)}/{N_{maj}(t)}} = c$ 
\end{center}

which translates to ratio of average degree of the minority and majority being less than $c$. We have the following equations governing the evolution of total degree for both groups  
\begin{align}
  \frac{\partial K_{\min}(t)}{\partial t} &= p \cdot m \cdot f
    + p \cdot m \cdot \frac{K_{\min}(t) + N_{\min}(t)}{K_{\min}(t) + K_{maj}(t) + N(t)} \nonumber \\
  &\quad - (1-p) \cdot r \cdot \frac{K_{\min}(t)}{N_{\min}(t)} \nonumber \\
  &\quad - (1-p) \cdot r \cdot \frac{K_{\min}(t)}{N_{\min}(t)} \cdot  \frac{K_{\min}(t)}{K_{\min}(t) + K_{maj}(t)} \nonumber \\
  &\quad - (1-p) \cdot (1-r) \cdot \frac{K_{maj}(t)}{N_{maj}(t)} \cdot  \frac{K_{\min}(t)}{K_{\min}(t) + K_{maj}(t)} 
\end{align}
\begin{align}
  \frac{\partial K_{maj}(t)}{\partial t} &= p \cdot m \cdot (1-f)
    + p \cdot m \cdot \frac{K_{maj}(t) + N_{maj}(t)}{K_{\min}(t) + K_{maj}(t) + N(t)} \nonumber \\
  &\quad - (1-p) \cdot (1-r) \cdot \frac{K_{maj}(t)}{N_{maj}(t)} \nonumber \\
  &\quad - (1-p) \cdot r \cdot \frac{K_{\min}(t)}{N_{\min}(t)} \cdot  \frac{K_{maj}(t)}{K_{\min}(t) + K_{maj}(t)}  \nonumber \\
  &\quad - (1-p) \cdot (1-r) \cdot \frac{K_{maj}(t)}{N_{maj}(t)} \cdot  \frac{K_{maj}(t)}{K_{\min}(t) + K_{maj}(t)} 
\end{align}

For the above calculations, we make the approximation that the fraction of minority neighbours of a node is $ \displaystyle \frac{K_{min}(t)}{K_{min}(t) + K_{maj}(t)}$ and the fraction of majority neighbours is $\displaystyle \frac{K_{maj}(t)}{K_{min}(t) + K_{maj}(t)}$. This is in agreement with the preferential attachment mechanism in our model. An edge is formed with a node with probability proportional to its degree, so the probability that a edge goes to a minority node is the total degree of minority nodes divided by the total degree of all nodes $\displaystyle \frac{K_{min}(t)}{K_{min}(t) + K_{maj}(t)}$. Since there is no group-based advantage in edge formation, this mean field approximation holds for nodes in either group.   

\begin{figure}[H]
	\centering
    	\includegraphics[width=0.9\linewidth]{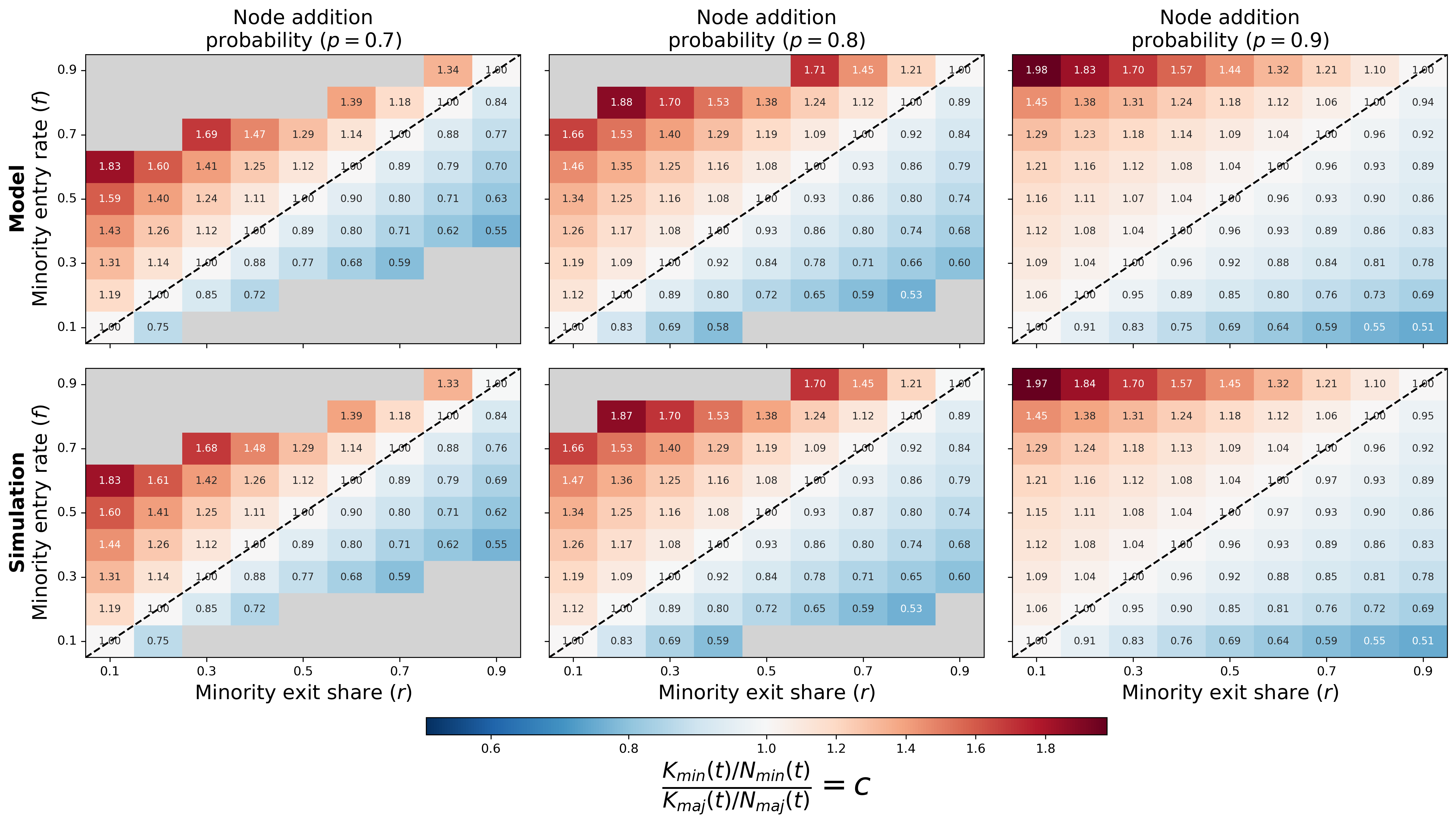}
	\caption{\textbf{Comparison of derived power inequality constant $c$ with simulations.} This figure compares the power inequality constant $c$ obtained from simulations against what is obtained from the analytical result. Results are averaged over $40$ simulations with network size $10^5$ and $m=5$.}
    \label{fig:Powerineq_comparison}
\end{figure}

Note that 
    \begin{align}
        \frac{\partial}{\partial t} \frac{K_{min}}{N_{min}} = \frac{\frac{\partial}{\partial t} K_{min}(t) \cdot N_{min}(t) - \frac{\partial}{\partial t}N_{min}(t) \cdot K_{min}(t)}{N_{min}(t)^2}
    \end{align}
and
    \begin{align}
        \frac{\partial}{\partial t} \frac{K_{maj}}{N_{maj}} = \frac{\frac{\partial}{\partial t} K_{maj}(t) \cdot N_{maj}(t) - \frac{\partial}{\partial t}N_{maj}(t) \cdot K_{maj}(t)}{N_{maj}(t)^2}
    \end{align}
We observe from simulations that the average degree for both the populations stabilise, allowing us to equate $(7)$ and $(8)$ to $0$. Let $\displaystyle x = \frac{K_{min}(t)}{N_{min}(t)}$ and $\displaystyle y = \frac{K_{maj}(t)}{N_{maj}(t)}$. Substituting in $(5)$ and $(6)$ gives \begin{align}
  x \cdot ( p \cdot f - (1-p) \cdot r) &= p \cdot m \cdot f
    + p \cdot m \cdot \frac{x \cdot N_{min}(t) + N_{\min}(t)}{x \cdot N_{min}(t) + y \cdot N_{maj}(t) + N(t)} \nonumber \\
  &\quad - (1-p) \cdot r \cdot x \nonumber \\
  &\quad - (1-p) \cdot r \cdot x \cdot \frac{x \cdot N_{min}(t)}{x \cdot N_{min}(t) + y \cdot N_{maj}(t)} \nonumber \\
  &\quad - (1-p) \cdot (1-r) \cdot y \cdot \frac{x \cdot N_{min}(t)}{x \cdot N_{min}(t) + y \cdot N_{maj}(t)} 
\end{align}
\begin{align}
  y\cdot (p \cdot(1-f) - (1-p)\cdot  (1-r) )&= p \cdot m \cdot (1-f)
    + p \cdot m \cdot \frac{y \cdot N_{maj}(t) + N_{maj}(t)}{x \cdot N_{min}(t) + y \cdot N_{maj}(t) + N(t)} \nonumber \\
  &\quad - (1-p) \cdot (1-r) \cdot y \nonumber \\
  &\quad - (1-p) \cdot r \cdot x \cdot \frac{y \cdot N_{maj}(t)}{x \cdot N_{min}(t) + y \cdot N_{maj}(t)} \nonumber \\
  &\quad - (1-p) \cdot (1-r) \cdot y \cdot \frac{y \cdot N_{maj}(t)}{x \cdot N_{min}(t) + y \cdot N_{maj}(t)} 
\end{align}
We can now use $(9)$ and $(10)$ to solve for $x$ and $y$. SymPy produced long equations, in four variables. In order to derive useful insight, we input values for $f,r,m,p$ and then solved for $x$ and $y$. The average degree obtained from these formulas are in excellent agreement with the simulations as seen in Figure \ref{fig:Powerineq_comparison}.

\subsection{Degree Exponents}
The following derivation follows from Deng et al. \cite{deng_2007_EffectNodeDeleting}. Let $N_{min} = \displaystyle N_{min}(t)/t$ and $N_{maj} = \displaystyle N_{maj}(t)/t$. Define $D(i,t)$ to be the probability that a node is added into the network at time step $i$, and has not been deleted until time step $t$, where $t \geq i$. Let $D_{maj}(i',t)$ denote the probability that the node added at time $i'$ has not been deleted from the system at time $t$, provided that the $i'{th}$ node belongs to the majority. Hence, $\displaystyle D_{maj}(i',t+1) = D_{maj}(i',t) \cdot \left( 1-\frac{(1-p)(1-r)}{N_{maj}(t)}\right)$. Therefore, 
\begin{align}
\frac{\partial D_{maj}(i',t)}{\partial t} = -\frac{(1-p)(1-r)}{N_{maj}(t)} \cdot D_{maj}(i',t) \end{align}
which gives, \begin{align} \displaystyle D_{maj}(i',t) = \left( \frac{t}{i'} \right) ^\frac{-(1-p)\cdot (1-r)}{N_{maj}} \end{align}
We multiply $D_{maj}(i',t)$ with the probability that a node was added at time $i$ and belongs to majority, so, \begin{align} D_{maj}(i,t) = p \cdot (1-f) \cdot \left( \frac{t}{i} \right) ^\frac{-(1-p)\cdot (1-r)}{N_{maj}}.\end{align}
Similarly, \begin{align} D_{min}(i,t) = p \cdot f \cdot \left( \frac{t}{i} \right) ^\frac{-(1-p)\cdot r}{N_{min}} \end{align}
Let $k_{maj}(i',t)$ denote the degree of $i'th$ node at time $t$ provided that the $i'th$ node is in majority. Let $S(t) = \sum_{i' \in maj}D_{maj}(i',t)(k_{maj}(i',t)+1) + \sum_{i' \in min}D_{min}(i',t)(k_{min}(i',t)+1)$ \begin{align}
\frac{\partial k_{maj}(i',t)}{\partial t} &= \left( \frac{p \cdot m}{S(t)} - \frac{(1-p) \cdot r \cdot \frac{K_{min}(t)}{K_{min}(t) + K_{maj}(t)}}{N_{min}(t)} - \frac{(1-p) \cdot (1-r) \cdot \frac{K_{maj}(t)}{K_{min}(t) + K_{maj}(t)}}{N_{maj}(t)} \right) \cdot k_{maj}(i',t) \nonumber \\ & + \frac{p \cdot m}{S(t)} \end{align} 
Let, \begin{align} \displaystyle \frac{A}{t} = \frac{p \cdot m}{S(t)} - \frac{(1-p) \cdot r \cdot \frac{K_{min}(t)}{K_{min}(t) + K_{maj}(t)}}{N_{min}(t)} - \frac{(1-p) \cdot (1-r) \cdot \frac{K_{maj}(t)}{K_{min}(t) + K_{maj}(t)}}{N_{maj}(t)} \end{align}  and \begin{align}
\displaystyle \frac{B}{t} = \frac{p \cdot m}{S(t)} \end{align} Note that both $A$ and $B$ are independent of $t$, $S(t)$ is of the form $t\cdot \sigma$ where $\sigma = (x+1)N_{min} + (y+1)N_{maj}$.

Therefore, $\displaystyle \frac{\partial k_{maj}(i',t)}{\partial t} = \frac{Ak_{maj}(i',t) + B}{t}$. When $\displaystyle A \cdot k_{maj}(i',t) + B > 0$, we get the solution \begin{equation} 
k_{maj}(i',t) = \frac{1}{A} \cdot \left( (Am+B) \cdot \left( \frac{t}{i'} \right) ^A - B \right)  \end{equation}
By the exact same analysis and if $i'$ is a minority node, when $A \cdot k_{min}(i',t) + B > 0$, we get the solution \begin{equation} 
	k_{min}(i',t) = \frac{1}{A} \cdot \left( (Am+B) \cdot \left( \frac{t}{i'} \right) ^A - B \right)  \end{equation}
To get the probability $p_{maj}(k,t)$ that a randomly selected majority node at time $t$ will have degree $k$,we need to calculate the
expected number of majority nodes $N^{maj}_k(t)$ with degree $k$ at time $t$. Then the $p_{maj}(k,t)$ can be obtained from $\displaystyle p_{maj}(k,t) = \frac{N_k^{maj}(t)}{N_{maj}(t)}$. Let $I_k^{maj}(t)$ represent the set of all possible majority nodes with degree $k$ at time $t$, we get \begin{align} p_{maj}(k,t) = \frac{1}{N_{maj}(t)} \cdot \Sigma_{i \in I_k^{maj}(t)} D_{maj}(i,t) \end{align} 
In the continuous-time approach, the number of nodes in $I_k^{maj}(t)$ is the number of $i's$ for which $k \leq k_{maj}(i,t) \leq k+1$,
and it is approximated to $\displaystyle |\partial k_{maj}(i,t) / \partial i | _{i = i_k}^{-1}$, where $i_k$ is the solution of the equation $k_{maj}(i,t) = k$. To proceed with our analysis, we make the approximation that all majority nodes in $I^{maj}_k(t)$ have the same surviving probability $D_{maj}(i_k,t)$. We get \begin{align}
	p_{maj}(k,t) = \frac{1}{N_{maj}(t)} \cdot D_{maj}(i_k,t) \cdot |\partial k_{maj}(i,t) / \partial i | _{i = i_k}^{-1}
\end{align}
From equation $(18)$, \begin{align}
	i_k = \left( \frac{Ak+B}{Am+B} \right) ^\frac{-1}{A} \cdot t
\end{align} and
\begin{align}
	\frac{\partial k_{maj}(i, t)}{\partial i} = -(Am+B) \cdot t^A \cdot \frac{1}{i^{A+1}}
\end{align} at $i = i_k$ \begin{align}
\frac{\partial k_{maj}(i,t)}{\partial i} | _{i = i_k} = \frac{-1}{t} \cdot \frac{(Am+B)^\frac{-1}{A}}{(Ak+B)^\frac{-(A+1)}{A}}
\end{align} Therefore, \begin{align}
|\frac{\partial k_{maj}(i,t)}{\partial i} | _{i = i_k}^{-1} = t \cdot (Ak+B)^\frac{-(A+1)}{A} \cdot (Am+B)^{\frac{1}{A}}
\end{align}
Substituting $i' = i_k$ in $D_{maj}(i',t)$, we get \begin{align} D_{maj}(i_k,t) = p \cdot (1-f) \cdot \left( \frac{Ak+B}{Am+B}\right)^{\frac{-1}{A} \cdot \frac{(1-p)(1-r)}{N_{maj}}} \end{align} Finally,
\begin{align} p_{maj}(k,t) = \frac{1}{N_{maj}} \cdot p \cdot (1-f) \cdot \left( \frac{Ak+B}{Am+B}\right)^{\frac{-1}{A} \cdot \frac{(1-p)(1-r)}{N_{maj}}} \cdot (Ak+B)^\frac{-(A+1)}{A} \cdot (Am+B)^{\frac{1}{A}} \end{align}
which gives the exponent \begin{align} \gamma_{maj} = \frac{1}{A} \cdot \frac{(1-p) \cdot (1-r)}{N_{maj}} + \frac{(A+1)}{A} \end{align}
By the same analysis, we get \begin{align} p_{min}(k,t) = \frac{1}{N_{min}} \cdot p \cdot f \cdot \left( \frac{Ak+B}{Am+B} \right) ^{\frac{-1}{A} \cdot \frac{(1-p)\cdot r}{N_{min}}} \cdot (Ak+B)^\frac{-(A+1)}{A} \cdot (Am+B)^{\frac{1}{A}} \end{align}

 \begin{align}
	\gamma_{min} = \frac{1}{A} \cdot \frac{(1-p)\cdot r}{N_{min}} + \frac{(A+1)}{A}
\end{align}

Note that our derivations hold only when $A \cdot k_{min}(i',t) + B > 0$. This translates to $A>0$. In order to understand the combined effects on $f$ and $r$, we have fixed $m=5$ in all our simulations. We also fix $p$ at various values and then vary $r$ and $f$. This is for simplification, and in these regimes $A>0$ for all $f,r$ and $p>0.6$. 
When $p=1, \displaystyle \gamma_{min} = \gamma_{maj} = 1 + 1/A$ where $A = tm/{S(t)}$. In this case, $S(t)$ is the total degree of the system at time $t$ added to number of nodes at time $t$. Therefore, $\displaystyle A = m/(2m+1)$ which gives $\displaystyle \gamma_{min} = \gamma_{maj} = 3 + 1/m$. In this setting, our model reduces to the bipopulated preferential attachment model as in \cite{PhysRevLett.85.4633}.

\begin{figure}[H]
	\centering
    \includegraphics[width=0.9\linewidth]{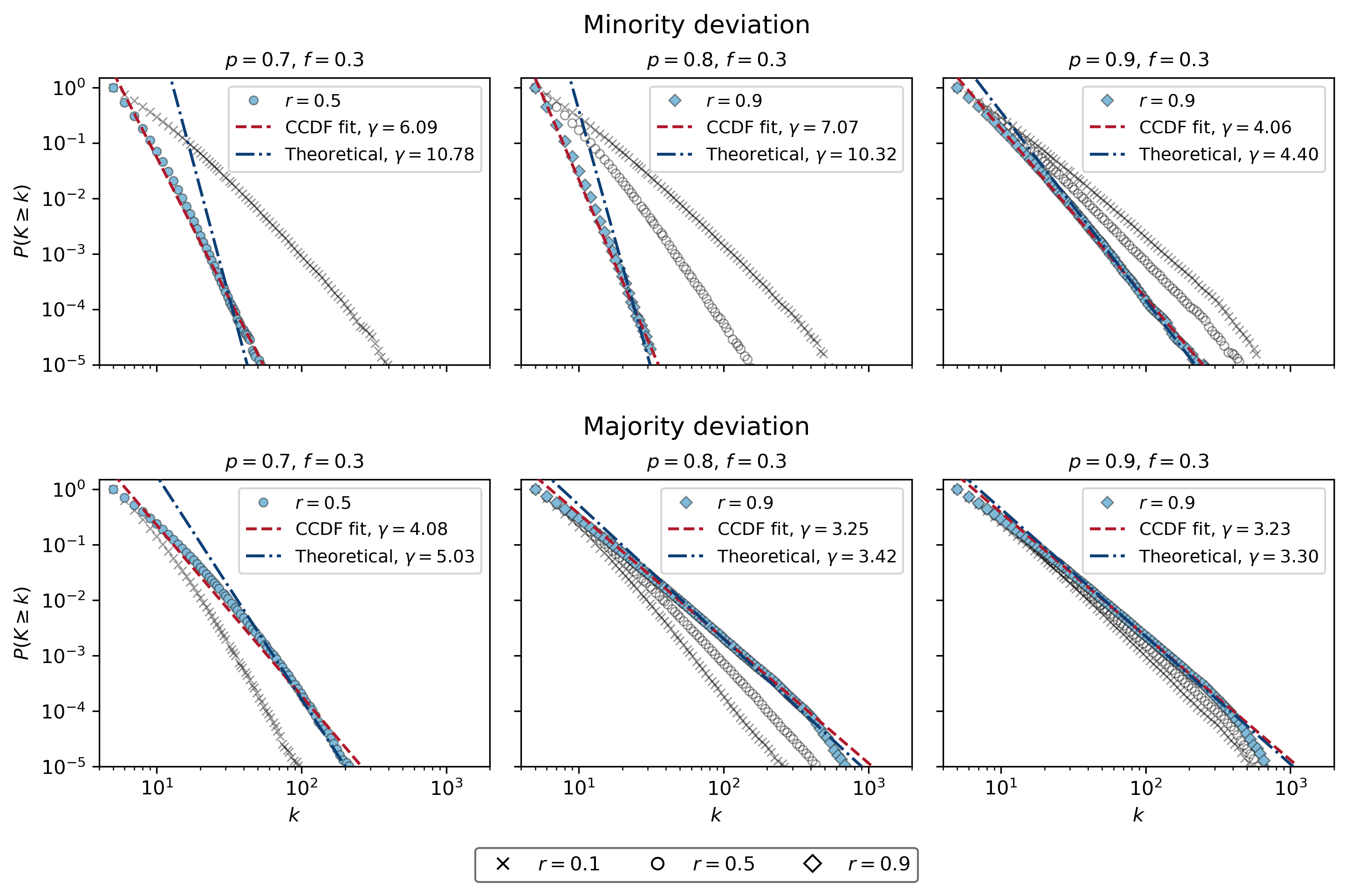}
	\caption{\textbf{The complementary cumulative degree distribution for majority and minority fixing $f = 0.3$ and varying $r$.}}
    \label{fig:ccdf_plot}
\end{figure}

Figure \ref{fig:ccdf_plot} shows the deviation of the theoretical exponent from the ccdf fit explicitly. For node addition probability $p = 0.7,0.8$ as minority exit share $r$ increases, calculated exponent deviates strongly from the fit for the minority group. At the same time, for the majority group, the two values become closer. As seen in Figure \ref{fig:deviation_plot}, for high values of $p$, the minority exponent does not deviate far throughout the range of $r$. Figure \ref{fig:ccdf_plot} supports this, the deviation is very low for $p = 0.9, f = 0.3$ and $r = 0.9$. Due to a high $p$, removals are rare and neither of the groups are heavily affected. As seen in Figure \ref{fig:deviation_plot}, for high $p,r$ and for all $f$, majority degree exponent is almost equal to the fit, again supported by the following plot which shows almost equal slopes for $p \in \{0.7,0.8,0.9\}$ and high $r$. 

\newpage
\noindent\textbf{Acknowledgements:} 
The authors thank Aalto University and the AScI International Summer Research Programme for funding this project. We acknowledge the computational resources provided by the Aalto Science-IT project. We would also like to thank Shuban R. Gupta for verifying the mathematical derivations.

\noindent\textbf{AI disclosure: } 
During the preparation of this work, the authors used AI (Claude, Opus 5.5) for assistance in generating scripts to produce plots based on data produced by our research, as well as to improve grammar and readability of the manuscript. The main ideas were developed solely by the authors. AI was used to check calculations; it found and helped fix a technical mistake in the approximation for the number of minority neighbours of a node, described in Methods. All content was verified and the authors take full responsibility for the final publication. 

\printbibliography

\end{document}